\documentclass[12pt]{iopart}

\pdfoutput=1

\usepackage{iopams}
\usepackage{graphicx}
\usepackage{mathtools}
\usepackage{tikz}
\usetikzlibrary{positioning,decorations.pathmorphing,
                decorations.markings,arrows}

\usepackage{tabularx}
\usepackage{colortbl}
\usepackage[export]{adjustbox}

\usepackage[normalem]{ulem}
\usepackage{xcolor}
\definecolor{Gray}{gray}{0.7}

\usepackage[colorlinks=true,
            linkcolor=blue,
            citecolor=cyan]{hyperref}

\usepackage{tocloft}

\newcommand{\be}{\begin{equation}}
\newcommand{\ee}{\end{equation}}
\newcommand{\bea}{\begin{eqnarray}}
\newcommand{\eea}{\end{eqnarray}}

\begin{document}



\title[Memory induced correlations between consecutive rare events]{ Long-term memory-induced correlations between successive occurrences of rare events in Gaussian processes } 

\author{Apurba Biswas$^{1}$, and
Thomas Gu\'{e}rin$^{1}$}

\address{$^1$ Univ. Bordeaux, CNRS, LOMA, UMR 5798, F-33400, Talence, France}

 \ead{apurba.biswas@u-bordeaux.fr, thomas.guerin@u-bordeaux.fr}

\date{\today}

\begin{abstract}
Events that occur on timescales much longer than the microscopic timescale of the underlying dynamics are referred to as rare events. For processes with long-term memory, which are ubiquitous across scientific disciplines, rare events exhibit correlations and clustering between their successive occurrences. 
Here, for Gaussian processes with long-term memory, we describe a perturbative theory that analytically predicts the effect of memory on the joint distribution of  successive passage times to a rarely reached threshold. 
 The theory is based on the formalism introduced in [Phys. Rev. Lett. \textbf{137}, 077101 (2026)] describing the statistics of the first and second occurrences of  rare events, starting from a stationary state. Here, it is extended to other initial conditions, and we  discuss the correlations between other observables, such as the duration of successive intervals in the stationary state, the last passage time or  the length of the current interval. We describe the deviations of the distributions of these observables with respect to   exponential distributions, thereby going beyond   Arrhenius laws.  We derive  explicit expressions for the covariance of successive passage times and for the  means of next passage time conditional on the duration elapsed for the previous one. These analytical results, validated by extensive stochastic simulations for both passive and active processes, shed light on the role of long-term memory in generating correlations between occurrences of rare events.
\end{abstract}

\maketitle

\tableofcontents

\section{Introduction}
\label{sec1-Introduction}

Many physical  and chemical processes are controlled by ``rare'' events, referring to  qualitatively unlikely events that can nevertheless have important consequences when they are realized. Rare events appear in many areas of science, such as in chemical physics (formation or rupture of bonds \cite{hanggi1990reaction,bullerjahn2014theory,bullerjahn2020non,bullerjahn2016analytical,jeppesen2001impact}), in climate dynamics (heat waves \cite{ragone2018computation}) or population~\cite{kamenev2008colored,dykman2008disease} dynamics, to name only but a few examples. An important question regarding rare events is how often they occur. In general, the occurrence of rare events is characterized by Arrhenius (or Kramers, or Eyring-Kramers...) laws, in which (i) the distribution of times to reach a rare event  (waiting times) is  exponential and does not depend on initial conditions, and (ii) the mean waiting time is exponentially large with the energy barrier that has to be overcome to reach the target configuration \cite{hanggi1990reaction} (or the pseudo-potential barrier for non-equilibrium systems~\cite{Freidlin1984,Maier1992,bouchet2016generalisation,delacruz2018minimum}). 
As a consequence, successive rare events are not correlated; the memory loss of initial conditions (or previous occurrences of rare events) can be intuitively understood as the consequence of the fact that time to reach the rare event is exponentially large with the (pseudo-)energy barrier over the noise, and becomes much larger than any characteristic memory time of the process. 

However, one may ask the question as to whether this property remains true for stochastic processes with long-term memory, i.e., for which the correlation function decays algebraically rather than exponentially, so that the memory time is formally infinite and cannot be smaller than Arrhenius times. Typically, such processes arise when the dynamics results from the evolution of an infinite number of degrees of freedom with broadly distributed timescales, for example, in the context of the dynamics of polymers~\cite{Panja2010}, proteins~\cite{kou2004generalized,Min2005,granek2005fractons,yang2003protein}, interfaces \cite{ReviewBray}, critical Ising models \cite{zhong2018generalized}, earthquakes \cite{lennartz2008long} or rainfalls \cite{bunde2013there}. In fact, many events in natural processes occur with long-range correlations. Prominent examples are heart rate sequences~\cite{peng1993long, bunde2000correlated}, neuron dynamics~\cite{middleton2003firing}, noncoding DNA sequences~\cite{peng1992long}, sequences of letters and
notes in literature and music~\cite{voss1975f}. Deviations from Arrhenius laws have been observed for processes with long-term memory, such as  the presence of non-zero correlations between successive occurrences of rare events  in the context of protein dynamics~\cite{lu1998single}  or the clustering of extreme events for geophysical time-series~\cite{bunde2005long}. Yet, theoretically, for Gaussian processes, it was proved decades ago that Arrhenius laws remain valid \cite{pickands1969asymptotic,pickands1969upcrossing} in the   rare event limit. Theories going beyond Arrhenius laws to calculate the distribution of first passage times or interval sizes neglect some aspects of memory \cite{goychuk2007anomalous,santhanam2008return,Sliusarenko2010} or rely on an approximate separation between relaxed and frozen modes  \cite{bullerjahn2020non}. These approaches do not consider correlations between successive occurrences. In another approach, deviations due to long-term memory were calculated for the mean time to reach a rare event \cite{Barbier2024}, and recently for the distribution of (and, thus, the correlations between) the first and second  occurrence of rare events for Gaussian processes with long-term memory~\cite{biswas2026correlations}. These results were obtained by analyzing trajectories after the first passage to take into account memory effects in a self-consistent way in the  rare event  limit.    

\begin{figure}
 \centering
\includegraphics[width=\columnwidth]{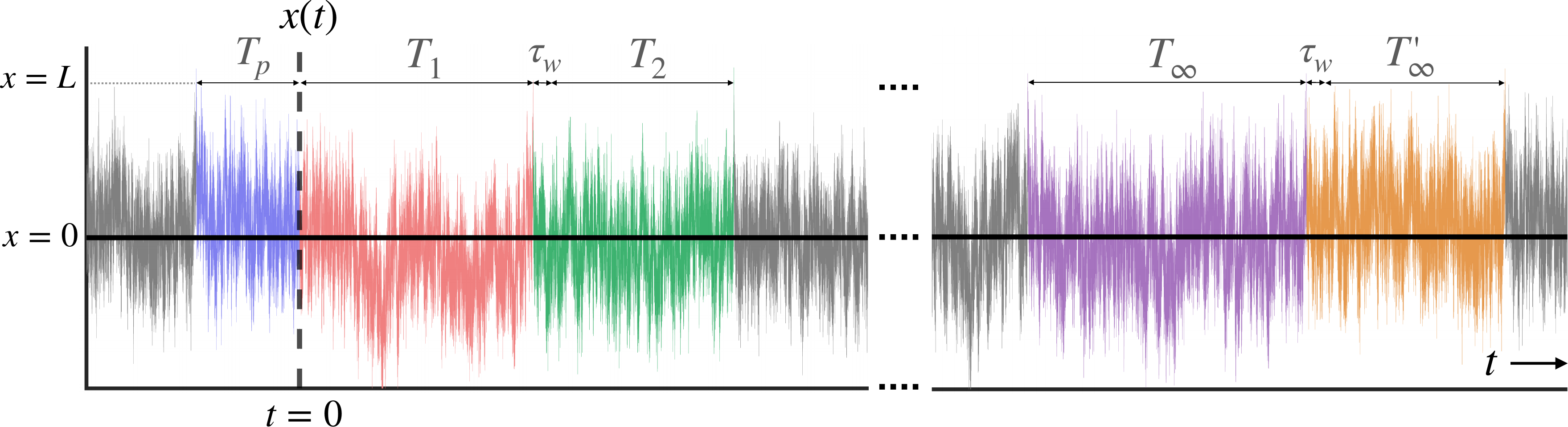}
\caption{\textbf{Sketch of the problem}. 
For a non-smooth Gaussian stochastic process $x(t)$ with long-term memory,   we define the first passage time $T_1$ to a rarely reached threshold $L$. We also define the last passage time $T_p$, the second passage time $T_2$ (defined after a small lag time $\tau_w$).   
We also define the duration of an interval between two crossing $T_\infty$ (after a randomly chosen crossing event) and the duration of next interval $T_\infty'$.   
Here, we calculate the distributions of these variables and the correlations between them in the rare event limit $L\to\infty$.   The shown trajectory corresponds to the passive process described by Eq.~\ref{GLE}, with $\alpha=1/2$ (see text).}
\label{FigSketch}
\end{figure}

The aim of the present paper is to present in detail the formalism of Ref.~\cite{biswas2026correlations} and to extend it to discuss the joint statistics of additional observables, such as the lengths of successive intervals between rare events, the first passage and the last passage time (defined as the time since the last occurrence of the rare event), or the length of the interval between successive rare events containing an arbitrarily chosen time.  
This enables us to address the following questions: right after a rare event, assuming that one knows the time at which the previous rare event had occurred, what is  the time to wait until the next rare event occurs ? And how much does this time depend on the time since the last observation of a rare event ? Or, if  one knows how much time has elapsed since the last occurrence of a rare event, what is the time to wait before the next one occurs ?

Here, we address these questions in the case that a rare event consists of the crossing of a threshold for a centered stationary Gaussian processes $x(t)$ with long-term memory (Fig.~\ref{FigSketch}), whose correlation function decays at long times
\begin{equation}
 \phi(\tau)\equiv  \frac{\langle x(t)x(t+\tau)\rangle}{\langle x^2(t)\rangle }\underset{\tau\to\infty}{\simeq} \frac{A}{\tau^{\alpha}}\label{llm},
\end{equation}
with $0<\alpha<1$ and $A>0$.   We will derive the joint laws for the duration of successive intervals, as well as for the first and last passage times within a given interval, by quantifying,  in a perturbative approach in the rare event limit, its deviation to exponential laws.  For example,  we show below that the joint distribution $F_\infty$ of successive interval durations, $T_\infty$ and $T'_\infty$, is given by
 \begin{align}
F_\infty(\tau_\infty, \tau_\infty')\simeq  &\frac{e^{-(\overline{\tau}_\infty+\overline{\tau}_\infty')}}{T^2_{\rm RE}} \Bigg[ 1 +   
 \varepsilon \frac{    (1-\alpha- \overline{\tau}_\infty)    }{\overline{\tau}_\infty^{\alpha}     (1-\alpha)}+
  \varepsilon \frac{    (1-\alpha-\overline{\tau}_\infty')    }{ (\overline{\tau}_\infty')^\alpha  (1-\alpha)}  \nonumber \\
& + \frac{\varepsilon}{ (\overline{\tau}_\infty+\overline{\tau}_\infty')^{\alpha}} \left( 1+ \frac{   (\overline{\tau}_\infty + \overline{\tau}_\infty' )^2  - 2 (2-\alpha) (\overline{\tau}_\infty+ \overline{\tau}_\infty')  }{ (2-\alpha) (1-\alpha)} \right) \Bigg],
\end{align}
where $\overline{\tau}_\infty=\tau_\infty/\langle T_\infty\rangle$, $\overline{\tau}'_\infty=\tau_\infty/\langle T_\infty\rangle$ and calculations are performed at first order in the parameter $\varepsilon=AL^2/(l^2\langle T_\infty\rangle^\alpha)$. Here, $l=\langle x^2\rangle^{1/2}$, and $L$ is the threshold size,  assumed to be much larger than $l$ so that crossing events are rare. As a consequence, the covariance of  successive interval durations, which would be zero in Arrhenius-like description, is finite in our theory and reads
\begin{align}
\frac{\text{cov}(T_\infty, T_\infty')}{ \langle T_\infty \rangle^2 }   \simeq  \frac{A\ L^2\  \Gamma(2-\alpha)}{l^2\  \langle T_\infty \rangle^{\alpha}}.
\end{align}
We also describe how  the expected value of the duration of an interval depends on the observed duration of the previous one:
\begin{align}
\frac{\langle T_\infty' \vert T_\infty=  \tau_\infty\rangle}{\langle T_\infty \rangle} \simeq 1 + \varepsilon \left[ \frac{(\tau_\infty/\langle T_\infty \rangle)^{1-\alpha}}{1-\alpha}  - \Gamma(1-\alpha)\right].
\end{align}
We also obtain similar expression for the joint distribution of the last and first passage times [see Eqs.~(\ref{joint dist fpt and lpt}), (\ref{covFormula}) and (\ref{PredictionCondTime})], as well as for the joint distribution of the duration of the current interval and the second passage time [Eqs. (\ref{covFormulaCurrNextInterval}) and (\ref{CondCurrentNxtIntervals})].

The paper is organized as follows. In Sec. \ref{sec2-The Model}, we present the hypotheses of the theory and show how to derive Arrhenius laws, and its correction induced by long-term memory, for the first passage time for a general class of non-stationary initial conditions. Then, in Sec. \ref{Joint distribution of successive intervals}, we find what initial conditions correspond to the situation just after a rare event, enabling us to characterize the statistics of the duration of successive intervals between rare events. In Sec.~\ref{Last and first passage, starting from a stationary state}, we discuss the correlation between last and first passage times to reach a rare threshold within a given interval length.  In Sec.~\ref{Length of the current interval and correlation with the successive interval}, we discuss the correlations between  the duration of the current interval and the second passage time.  In Sec.~\ref{sec: Numerical validation}, we provide a numerical check of our theoretical results by comparing them with simulations for passive and active Gaussian processes with long-term memory. Finally, Sec.~\ref{sec:conclusion} contains the summary of the current study and its future implications.

\section{Distribution of first passage times to a rarely reached threshold for general initial conditions}
\label{sec2-The Model} 

\subsection{Hypotheses}
We consider a continuous, non-smooth, Gaussian  stochastic  process $x(t)$ evolving in continuous time $t$, with covariance $\gamma_0(t,t')$ and mean $m_0(t)$. 
To account for nonstationary initial conditions, rather than assuming that $x(t)$ is stationary, we assume that $x(t)$ becomes stationary and centered at long times, meaning that its mean vanishes ($m_0(t)\to0$ for large $t$) and that one can define $l^2=\langle x^2(t)\rangle_{t\to\infty}$, and $\phi(\tau)\equiv \lim_{t\to\infty}\gamma_0(t,t+\tau)/l^2 $. This function $\phi$ is assumed to satisfy the long-term memory property defined in Eq.~(\ref{llm}), that is $\phi(t\to\infty)\simeq A/t^{\alpha}$.  
At short timescales, we assume that 
\begin{align}
\phi(t\to 0)\simeq 1-\kappa \ t^{2H} / (2l^2), \label{PhiShortTimes}
\end{align}
 with $0<H<1$, and $\kappa>0$. The hypothesis $H>0$ is needed to obtain a continuous process, while the condition $H<1$ ensures that the process is non-smooth \cite{ReviewBray}, \textit{i.e.,} the trajectories are continuous but nowhere differentiable, as for Wiener's process.   

To fix the ideas, let us mention that these hypotheses are realized if $x(t)$ is the position of an overdamped particle diffusing in a harmonic potential (with stiffness $k$), submitted to  non-instantaneous friction   with power-law kernel $K(t)=K_{\alpha}/[\Gamma(1-\alpha)t^{\alpha}]$, at temperature $\mathcal{T}$,  so that it  obeys the Generalized Langevin Equation (GLE) 
\begin{align}
 &\int_{0}^t dt' K(t-t')\dot{x}(t')=-k\  x(t)+\xi(t), &  \langle \xi(t)\xi(t')\rangle= k_B\mathcal{T}K(\vert t-t'\vert)\label{GLE},
\end{align}
where the Gaussian noise $\xi(t)$  is centered. In this case,  $\phi(\tau)=E_{\alpha}(-\tau^\alpha k/K_{\alpha})$ where $E_\alpha$ is Mittag-Leffler function such that at long times, $\phi(\tau)$ behaves as Eq.~(\ref{llm}) with  $ A=K_{\alpha}/[\Gamma(1-\alpha)k]$, $\alpha=2H$. In turn, the process at short times is characterized by $\kappa=2k_B\mathcal{T}/[\Gamma(1+\alpha)K_\alpha]$~\cite{Barbier2024}. The choice of a fixed initial condition $x(0)=x_0$ corresponds to $m_0(t)=x_0 \phi(t)$ and $\gamma_0(t,t+\tau)=l^2[\phi(\tau)-\phi(t)\phi(t+\tau)]$. 
Importantly, in this case we see that $m_0(t)$ converges to zero as $1/t^\alpha$ whereas $\gamma_0(t,t+\tau)$ converges to its limiting value as $1/t^{2\alpha}$, thus much faster than $m_0$. We shall assume that this property holds for the process under study.  
$x(t)$ can therefore describe a number of physical processes, such as a tracer particle in a viscoelastic fluid in a harmonic potential \cite{mason1995optical}, a tagged monomer of a long  attached polymer \cite{Panja2010}, or the  distance between two protein residues \cite{Min2005}. However, we stress that other processes satisfy  our hypotheses, including the model of active particles with colored noise and instantaneous friction 
in a harmonic potential that was considered in Ref. \cite{Sliusarenko2010} (see Section~\ref{sec:active process}). 

We define a threshold value  $L$, and we study the statistics of the first passage time (FPT), called $T$, of $x(t)$ to this threshold value, in the limit where $L$ is high compared to the typical fluctuations of the process ($L\gg l$). This limit is called the rare event limit. In this section, we focus only the distribution of the FPT, but we will see in the next sections how to deduce the statistics of various observables, since we will show that $T$ can represent the variables $T_1,T_2,...T_\infty$ for appropriate choices of initial conditons $m_0$. 


\subsection{Derivation of Arrhenius (or Kramers) laws and identification of time-scales}

Since Kramers escape times usually depend on the dynamics of the particle near the top of the (pseudo)-potential barrier, here identified as $x=L$, we first identify the characteristic timescale $t^*$ at which this dynamics takes place. The trajectories $x(t)$ conditional to $x(0)=L$ display a mean $m_s$ and a variance $\psi_s$ that can be obtained by using general formulas for conditional Gaussian distributions~\cite{Eaton1983}, leading to
\begin{align}
&m_s(\tau)\equiv  {\lim_{t\to\infty}\langle x(t+\tau)\rangle_{x(t)=L} = }L\ \phi(\tau),\label{ms} \\
&\psi_s(\tau)\equiv {\lim_{t\to\infty} \text{var}(x(t+\tau))_{x(t)=L }  =}  l^2\ [1-\phi^2(\tau)] \label{psis}.
\end{align}
Using the behavior (\ref{PhiShortTimes}) of $\phi$, we see that, at short times, the average displacement $m_s(0)-m_s(t)\simeq L \kappa t^{2H}/(2l^2)$ becomes comparable to the fluctuations $\psi_s^{1/2}(t)\simeq \sqrt{\kappa}\ t^{H}$ at the timescale $t^*$ (and the associated displacement $l^*$) defined by 
$t^*=[l^2/(L\sqrt{\kappa})]^{1/H}$ and  $l^*=l^2/L$ \cite{Barbier2024}. 
Note that,  for large $L$, one has $l^*\ll L$ and $t^*\to0$. The quantities $l^*$ and $t^*$ thus define the characteristic length-scale  and timescale  of the dynamics respectively, near the threshold.

Now, let us give a simple argument to derive the local form of Arrhenius (or Kramers) laws for $T$ in the limit $L\to\infty$. This argument was given in Ref. \cite{biswas2026correlations} but we reproduce it here for the sake of clarity. 
Our starting point is the following generalized renewal equation \cite{guerin2016mean}
\begin{align}
p(L,t)=\int_0^t du \ F(t-u) \ p(L,t\vert T=t-u) \label{RenewalEq},
\end{align}
where $t>0$, $F$ is the probability density function (PDF) of FPTs, and $p(L,t\vert T=\tau)$ is the probability density of observing $x(t)=L$ given that the value of the FPT is $\tau$ (if the process is allowed to continue its dynamics after the first passage). Finally, $p(L,t)$ is the probability density of observing $x(t)=L$. 
At large $t$, $p(L,t)\to p_s(L)$, where $p_s(x)$ is the stationary PDF of the process $p_s(x)=e^{-x^2/(2l^2)}/\sqrt{2\pi l^2}$.
The above equation (\ref{RenewalEq}) is exact and is obtained on partitioning the probability to observe $x(t)=L$  over the values of the FPT, which is necessarily smaller than $t$ if $x(t)=L$, due to the non-smooth property of trajectories. 

Dimensional analysis indicates that the PDF of $x(t)$ at timescales $t^*$ is of order $1/l^*$, so that we can assume that, for $u=\mathcal{O}(t^*)$, 
\begin{align}
&p(L,t  \vert T=t-u)\simeq 
\frac{1}{l^*}q^*(u/t^*),& (u=\mathcal{O}(t^*)),\label{PropagtStar}
\end{align}
where $q^*$ is a dimensionless function and we have assumed that the statistics of trajectories just after the FPT does not depend on the value of the FPT. Next, we call $T_{\rm RE}$ the mean FPT in the rare event  limit, which will be   much larger than all other timescales of the problem. When the time after the FPT is of the order $u=\mathcal{O}(T_{\rm RE})$, we expect that one can replace the PDF of $x$ by the stationary PDF:
\begin{align}
&p(L,t  \vert T=t-u)\simeq 
p_s(L),& (u=\mathcal{O}(T_{\text{\rm  RE}})). \label{PropagTRE}
\end{align}
Note that we may expect that the convergence to $p_s$ is slow due to long-term memory, inducing corrections that will be taken into account later. 
Now, it is obvious that $F(t)$ varies at this timescale $T_{\rm  RE}$. 
To proceed further, we decompose the integral over $u$ in Eq.~(\ref{RenewalEq})  into two parts: one for $u=U t^*$ [with finite $U$, where we use Eq.~({\ref{PropagtStar})], and another part for $u\sim T_{\rm RE}$ [where we use Eq.~(\ref{PropagTRE})].  Using this procedure, we obtain
\begin{align}
p_s(L)=\frac{F(t)}{l^*}t^*     \int_0^\infty dU  q^*(U)+ \int_0^t du \ F(t-u) p_s(L). \label{SimpleRen}
\end{align}
When one writes this equation, one implicitly assumes that one can neglect the contributions of timescales that are much larger than $t^*$ and much smaller than $T_{\rm RE}$, this technical point is justified in Ref.~\cite{biswas2026correlations}. 
Equation  (\ref{SimpleRen}) is an integral equation for $F$ that can be readily solved, yielding
\begin{align}
&F(t)\simeq \frac{e^{-t/T_{\rm RE}}}{T_{\rm RE}},& T_{\rm RE}=\frac{t^*  c_H}{l^* p_s(L)}, \label{TRE}
\end{align}
where $c_H=\int_0^\infty dU q^*(U)$ is a numerical constant depending only on $H$. As expected, we obtain the exponential distribution, which is the memory less distribution characteristic of the Arrhenius law (if the target has not been reached before $t$, the distribution of waiting times to $L$ after $t$ is exactly equal to the initial exponential distribution). The above formula is consistent with the mathematical results of Pickands \cite{pickands1969asymptotic,pickands1969upcrossing} and previous results \cite{levernier2020kinetics}, the value of $c_H$ can be obtained by analyzing the trajectories in the future of the FPT, at the timescale $t^*$  \cite{levernier2020kinetics}.  We remark that $T_{\rm RE}\propto 1/p_s(L)\propto e^{L^2/(2l^2)}$, confirming that reaching a threshold $L$ is  rare in the limit $L\gg l$. In fact, for the example where $x(t)$ satisfies the GLE  (\ref{GLE}), $L^2/(2l^2)=\Delta E/k_B\mathcal{T}$, where $\Delta E= k L^2/2$ is the energy barrier to be overcome to reach $L$, confirming that the law for $T_{\rm RE}\sim e^{\Delta E/k_B\mathcal{T}}$ is  a form of Arrhenius or Kramers law. 

\subsection{ Deviations to Arrhenius law due to long-term memory} 

 We now proceed to the evaluation of the effects of long-term memory, which so far have been neglected. This requires  evaluating the difference between $p(L,t\vert T=t-u )$ and $p_s(L)$ at the scale $T_{\rm RE}$ in Eq. (\ref{RenewalEq}).  
We assume that the process $x(t)$, conditional to the FPT taking the value $T=\tau$ is a Gaussian process, for which the covariance is the covariance of the original process $x(t)$ conditional to $x(\tau)=L$ (instead of being at $L$ at $\tau$ for the first time).
This assumption is a generalization of similar approximations that have proved to be accurate in other contexts~\cite{levernier2020kinetics,levernier2019survival,guerin2016mean}, and for the calculation   of the FPT after a stationary state it turns out to be exact at the scale $T_{\rm RE}$ in the rare event limit $L\to\infty$ (see the proof in Ref.~\cite{biswas2026correlations}).
Then the PDF of $x$ after the FPT is determined by the average 
\begin{align}
\mu(t \vert \tau) \equiv \mathbb{E}(x(t) \vert T=\tau).  
\end{align}
We  need to determine the scaling of $\mu$ when $t$  is of the order of the characteristic timescales $t^*$ and $T_{\rm RE}$.  
Since the characteristic displacement at the scale $t^*$ is $l^*$, the relevant scaling for $\mu$ at the scale $t^*$ reads 
\begin{align}
&\mu(t\vert t-u)=L-l^* f(u/t^*), & u=\mathcal{O}(t^*), \label{ScalingMu}
\end{align}
with $f $ a scaling function characterized in Ref.~\cite{levernier2020kinetics}. Note that this form is consistent with the form of the PDF of $x(t)$ at the scale $t^*$ after the FPT, which is given by Eq.~(\ref{PropagtStar}) with $q^*(U)=e^{-f^2/(2U^{2H})}/\sqrt{2\pi U^{2H}}$. At  the scale $T_{\rm RE}$, we postulate:
\begin{align}
&\mu(t \vert  t-u)\simeq 
\frac{L A}{T^{\alpha}_{\rm RE}} R\left(\frac{u}{T_\mathrm{RE}},  \frac{t-u}{T_\mathrm{RE}}\right), &u=\mathcal{O}(T_{\rm RE}), \label{ScalingMuOrderTRE} 
\end{align}
where $R$ is a dimensionless functions of order unity. 
Here, by convention the first argument of $R$ is the time elapsed after the FPT. 
The justification for this scaling, apart from mathematical self-consistency, comes from the remark that the decay of the average of $x(t)$, given that $x(0)=L$ after a stationary state, is given by
\begin{align}
&m_s(t) \simeq L \frac{A}{t^\alpha}= \frac{LA}{T_{\rm RE}^\alpha}\times  \frac{1}{\overline{t}^\alpha}. 
\end{align} 
Hence,  one can reasonably expect that the average of $x(t)$ conditional to some values of the FPT (at which $x$ takes the value $L$) also scales as $AL/T_{\rm RE}^\alpha$ at timescales $T_{\rm RE}$.  Here, we will also assume that the average of $x(t)$ also satisfies this scaling
\begin{align}
m_0(t)=\frac{L A}{T_{\rm RE}^\alpha}R_0(\overline{t}), \label{ScalingR0}
\end{align}
for some finite function $R_0$. As mentioned above, this scaling is relevant when the initial condition is a stationary distribution conditional on $x(0)=x_0$, which corresponds to $R_0(\overline{t})=x_0/(L\overline{t}^\alpha)$. We will also show that the scaling (\ref{ScalingR0}) is relevant when one takes as initial condition a previous passage to the threshold. With these hypotheses, using known formulas on conditional Gaussian distributions~\cite{Eaton1983}, we obtain for the covariance
\begin{align}
\gamma(t,t'\vert\tau)\equiv \text{cov}(x(t),x(t')\vert x(\tau)=L)=\gamma_0(t,t')-\frac{\gamma_0(t,\tau)\gamma_0(t',\tau)}{\gamma_0(\tau,\tau)} \nonumber\\
\underset{t,t',\tau\sim T_{\rm RE}}{\simeq} l^2\phi(\vert t-t'\vert) - l^2\phi(\vert t-\tau\vert)\phi(\vert t'-\tau\vert). \label{SigmaCond}
\end{align}
Using the asymptotic properties of $\phi$, we thus obtain
\begin{align}
\gamma(t,t\vert t-u) = 
  \begin{cases}
 \kappa \ u^{2H} ,& u=\mathcal{O}(t^*),\\
 l^2 ,  & u=\mathcal{O}(T_{\rm RE}).
\end{cases} 
\end{align}
We may now calculate the PDF of $x$ after the FPT as $p(L,t\vert T=\tau)=e^{-(L-\mu(t,\tau))^2/(2\gamma(t,t\vert \tau))}/\sqrt{2\pi\gamma(t,t\vert \tau)}$. With the above expressions, we obtain
\begin{align}
&p( L,t\vert  T=t-u)  \simeq \begin{cases} 
q^*(u/t^*) / l^*, & u=\mathcal{O}(t^*),\\
p_s(L) \left[1+\varepsilon R (\bar{u}, \bar{t}-\bar{u}) \right], &   u=\mathcal{O}(T_{\rm RE}), 
\end{cases} \label{PROPAGCOND0}
\end{align}
where  we have used the notations $\overline{t}=t/T_{\rm RE}$ and $\overline{u}=u/T_{\rm RE}$, and we have introduced the parameter 
\begin{align}
\varepsilon\equiv \frac{A L^2}{l^2T_{\mathrm{RE}}^\alpha},
\end{align}
 which will be a key small parameter of our theory. Equation (\ref{PROPAGCOND0}) suggests that one should look for corrections to the distribution of FPTs at order $\varepsilon$, of the form 
\begin{align}
&F(t)\simeq \frac{1}{T_{\mathrm{RE}} }\left[ e^{- \overline{t}}+\varepsilon\  F_1 ( \overline{t} ) + ...  \right], \label{ExpanF}
\end{align}
where the leading order term already takes into account the exponential form of the Arrhenius law. 

For the PDF of $x(t)$ following the initial condition, at scale $t\sim T_{\rm RE}$  we obtain
\begin{align}
p(L,t) = \frac{e^{-(L-m_0(t))^2/(2\gamma_0(t,t))}}{\sqrt{2\pi \gamma_0(t,t')}}\simeq p_s(L)(1+\varepsilon R_0(\overline{t})). \label{043}
\end{align}
Using Eqs.~(\ref{ExpanF}), (\ref{PROPAGCOND0}) and  (\ref{043})  to evaluate all the terms in the generalized renewal equation (\ref{RenewalEq}), again taking into account the contributions for $u$ of the order of $t^*$ and $T_{\rm RE}$, one obtains an equation which reduces  to   (\ref{SimpleRen}) at lowest order, with additional terms at order $\varepsilon$ which, once collected, read
 \begin{align}
 & R_0(\overline{t})
 =  F_1( \overline{t})  +  \int_0^{\overline{t}}d\overline{u} \left[ e^{- (\overline{t}-\overline{u})}  R (\bar{u}, \bar{t}-\bar{u})+   F_1( \overline{t}-\overline{u})\right] 
 .     \label{EqForh}
 \end{align}
This equation defines $F_1$ if  $R$ is known. To obtain a closed formalism, we must form a self-consistent equation for $R$. To this end,  following  \cite{guerin2016mean}, we write the generalized renewal equation (\ref{RenewalEq}) with one additional time in the future of the first passage,
\begin{align}
&p( x_{1}, t+t_{1}; L,t) =   \int_0^{t}du F( t-u)   p( x_{1}, t+t_{1}; L,t  \vert T=t-u).
\end{align}
Multiplying the above equation by $x_{1}$ and integrating over it leads to
\begin{align}
\mathbb{E}&(x(t+t_{1})\vert x(t)=L)p( L,t) \nonumber\\
&=  \int_0^{t}du \ F( t-u) \ p( L,t \vert  T=t-u) \mathbb{E}(x(t+t_{1})\vert  T=t-u; x(t)=L) \label{SeflConsMean2var0}.
\end{align}
Now, we evaluate all the terms in the above equation (\ref{SeflConsMean2var0}) when $ t_{1},t$ are of order $T_{\rm RE}$. The conditional means can be related to $\mu $ using formulas for conditional distributions.   
\begin{align}
\mathbb{E}(x(t+t_{1})\vert  T=t-u; x(t)=L)= \mu(t+t_1\vert t-u)-(\mu(t\vert t-u)-L)\frac{\gamma(t+t_1,t \vert t-u)}{\gamma(t,t\vert t-u)},\nonumber\\
\end{align}
where $\gamma$ is given by Eq. (\ref{SigmaCond}). When $u=\mathcal{O}( T_{\rm RE})$, we obtain
\begin{align}
\mathbb{E}(x(t+t_{1})\vert  T=t-u; x(t)=L) \simeq \frac{LA}{T_{\rm RE}^\alpha}\left(R(\overline{t}_1+\overline{u},\overline{t}-\overline{u})+\frac{1}{\overline{t}_1^\alpha}\right),\label{0421}
\end{align}
whereas if $u=\mathcal{O}(t^*)$ we have
\begin{align}
\mathbb{E}(x(t+t_{1})\vert  T=t-u; x(t)=L)  \simeq \frac{LA}{T_{\rm RE}^\alpha} \left(R(\overline{t}_1+\overline{u},\overline{t}-\overline{u})+\frac{l^*}{L} f\left(\frac{u}{t^*}\right)\right)\simeq \frac{LA}{T_{\rm RE}^\alpha}  R(\overline{t}_1 ,\overline{t}).\label{0422}
\end{align}
One sees that in this case the condition $x(t)=L$ is already included in the condition $T=t-u$ with small $u$. 
Last, 
\begin{align}
\mathbb{E}(x(t+t_{1})\vert x(t)=L)=&\ m_0(t+t_1)-(m_0(t)-L)\frac{\gamma_0(t+t_1,t)}{\gamma_0(t,t)}\nonumber\\
\simeq &\ \frac{LA}{T_{\rm RE}^\alpha}\left(R_0(\overline{t}_1+\overline{t}) +\frac{1}{\overline{t}_1^\alpha}\right). \label{0423}
\end{align}

Now, using the above expressions (\ref{0421}), (\ref{0422}) and  (\ref{0423}) to evaluate all terms in (\ref{SeflConsMean2var0}), in which one takes into account the contributions coming from $u\sim t^*$ and  $T_{\rm RE}$, we find
\begin{align}
R_0(\bar{t}+\bar{t}_1)  + \frac{1}{\bar{t}_1^\alpha}= e^{-\bar{t}} R \left(\bar{t}_{1}, \bar{t} \right) +  \int^{\bar{t}}_0 d\bar{u} \ e^{- (\bar{t}-\bar{u}) } \ \left[R\left(\bar{t}_{1} +\overline{u},  \bar{t}- \bar{u} \right)+\frac{1}{\overline{t}_1^\alpha}\right].
  \label{eq for M}
\end{align}
This equation defines $R$. Equations (\ref{EqForh}) and (\ref{eq for M}) form a   closed system of equations  for $R,F_1$ that enables the complete characterization of the effect of long-term memory and initial conditions on first passage times, at order $\varepsilon$.  
The solution of these equations for $R_0=0$ is given in Ref.  \cite{biswas2026correlations} and can be generalized for any $R_0$ using the principle of superposition of solutions. 
The solution of Eq.~(\ref{eq for M}) reads 
\begin{align}
&R (\overline{t},\overline{\tau}) =  R^*(\overline{t},\overline{\tau})+ R_0(\overline{t}+\overline{\tau}) , & \text{with}\ \  R^*(\overline{t},\overline{\tau})=\frac{  \overline{t}^{-\alpha} \left( 1-\alpha+\ \overline{t}\right)-  (\bar{t}+\bar{\tau})^{1-\alpha}}{1-\alpha}. \label{EqForRandR0} 
\end{align} 
Using (\ref{EqForh}), (\ref{ExpanF}) and (\ref{EqForRandR0}), we can write $F$, for any $R_0$, as 
 \begin{align}
F(\bar{t})&\simeq \frac{e^{-\bar{t}}}{T_{\rm RE}}\left\{1+\varepsilon  \left[ \bar{t}^{1-\alpha} \frac{(\bar{t}-2+\alpha)}{(2-\alpha)(1-\alpha)}+ R_0(\bar{t}) - \int^{\bar{t}}_0 d\bar{\tau} \  R_0(\bar{\tau})  \right]\right\}.  \label{F1withR0}
\end{align}
The above expression for $F$ provides the first non-exponential correction  to the distribution of FPTs in the presence of long-term memory for any   initial condition governed by the function  $R_0$.  
 
This expression is valid for finite values of $\overline{t}$, when taking the rare event limit, as suggested by the fact that corrections will overcome the leading order term for large $\overline{t}$. However, since the leading order and the correction term become exponentially small for large $\overline{t}$ this restriction may not be important when calculating all the moments of the distribution. Similarly, we do not expect our theory to give accurate results for infinitely small $\overline{t}$ since only the behavior of $F$ at the timescale $T_{\rm RE}$ can be obtained with our approach. 

\section{Joint distribution of successive intervals \label{Joint distribution of successive intervals}}

In this section, we shall see how to use the formulas for the FPT distribution with non-equilibrium conditions to deduce results on the PDF of the duration of intervals between successive rare events. Here, we need to specify what we mean with intervals, since for non-smooth processes  once  the threshold is reached, it is crossed again infinitely many times after the first crossing. After a crossing, $x(t)$ will remain close to the threshold during a time of the order of $t^*$, and we shall consider any crossing during this time as belonging to the same event. Hence, we introduce a lag-time, $\tau_w$, and, after a crossing at $t$, we define the next crossing time as the first passage time to the threshold, when one starts at $t+\tau_w$ as the new origin of times. In this way, we can define successive intervals even for non-smooth processes, and we expect that their statistics does not depend on $\tau_w$ as long as $t^*\ll \tau_w\ll T_{\rm RE}$.  This definition of recrossing is similar to that of Pickands \cite{pickands1969upcrossing}, who introduced $\epsilon-$upcrossing events, that is when $x(t)$ reaches $L$ at $t$ without any crossing at times less than $\epsilon$ before the crossing. 

Now, starting from a stationary state, we can define the successive interval durations $T_1,T_2,T_3$...  and we would like to know the PDF of $T_i$ for $i\to\infty$. We call $T_\infty$ the duration of an interval in the stationary state. Its PDF can be obtained by appropriately choosing the value of $R_0$ and applying the theory of the previous section. The argument is that, in the future of a crossing event, the average trajectory  must be equal to the average trajectory after the previous one, which is $R_0$. Since the PDF of interval length is, at leading order, an exponential, this leads to the equation 
$R_0(\bar{t})=\int_0^\infty d\bar{\tau}  e^{-\bar{\tau}} R(\bar{t},\bar{\tau})$. Using the relation (\ref{EqForRandR0}) between $R$ and $R_0$, we obtain 
\begin{align}
R_0(\bar{t}) = \int_0^\infty d\bar{\tau} e^{-\bar{\tau}} [R^*(\bar{t},\bar{\tau}) + R_0(\bar{t}+\bar{\tau}) ].
\end{align} 
The solution of this equation reads $R_0(\bar{t})=1/\bar{t}^\alpha$ after simplification. So, if one chooses this value of $R_0$, the situation after the first crossing is identical on average to the initial situation, corresponding to the hypothesis that one starts just after a crossing event, in the stationary state. Of note, at the timescale $T_{\rm RE}$, after a crossing, the average trajectory is identical to the average trajectory following a stationary state conditional on $x=L$. This is not obvious since it is not true at the scale $t^*$. With this choice of $R_0$, the distribution of FPTs now becomes the distribution of interval lengths. Using Eq.~(\ref{F1withR0}) and $R_0(t)=1/t^\alpha$, we find that the PDF of interval durations $T_\infty$ reads at order $\varepsilon$:
\begin{align}
F_\infty(\tau_\infty)\simeq \frac{e^{-\overline{\tau}_\infty}}{T_{\rm RE}}\left(1+\varepsilon  \frac{ 2- 4\overline{\tau}_\infty + \overline{\tau}_\infty^2 - 3 \alpha + 2 \overline{\tau}_\infty \alpha + \alpha^2 }{\overline{\tau}_\infty^{\alpha}(2-\alpha) (1-\alpha)}\right),  \label{correctionForPDFinterval}
\end{align}
with $\overline{\tau}_\infty=\tau_\infty/T_{\rm RE}$.

As a by product of this calculation, the average trajectory after the end of the interval reads
\begin{align}
&\mathbb{E}(x(t)\vert T_\infty= \tau_\infty)= \frac{LA}{T_{\rm RE}^\alpha} R_\infty(\overline{t},\overline{\tau}_\infty),
&\text{with}\ \  R_\infty(\overline{t},\overline{\tau}_\infty)= R^*(  \overline{t},\overline{\tau}_\infty) +\frac{1}{(\overline{t}+\overline{\tau}_\infty)^\alpha}. 
\end{align}
Let us call $T_\infty'$ as the duration of the interval following $T_\infty$. The statistics of $T_\infty'$, given an observed value of $T_\infty$, is then directly obtained by using (\ref{F1withR0}) in which one choses the initial condition $R_0(\overline{\tau} )=R_\infty(\overline{\tau}  ,\overline{\tau}_\infty) $, leading to 
\begin{align}
&F_\infty(\tau_\infty'\vert T_\infty=\tau_\infty)\nonumber \\
&=   \frac{e^{-\overline{\tau}_\infty'}}{T_{\rm RE}}\Bigg\{1+ \varepsilon \frac{\overline{\tau}^{-\alpha}_{\infty} (\overline{\tau}_{\infty}')^{-\alpha} (\overline{\tau}_{\infty} + \overline{\tau}_{\infty}')^{-\alpha}}{(2-\alpha)(1-\alpha)}  \Big( (\overline{\tau}_\infty + \overline{\tau}_\infty')^{\alpha} \big(\overline{\tau}_\infty (\overline{\tau}_\infty')^{\alpha} (2-\alpha-\overline{\tau}_\infty) \nonumber \\
& \ + \overline{\tau}^{\alpha}_\infty (2-\alpha) (1-\alpha-\overline{\tau}_\infty')\big)  + \overline{\tau}^{\alpha}_\infty (\overline{\tau}_\infty')^{\alpha} \big(2+\alpha^2 - 4 (\overline{\tau}_\infty + \overline{\tau}_\infty') + (\overline{\tau}_\infty + \overline{\tau}_\infty')^2 \nonumber \\
& \  -\alpha (3-2(\overline{\tau}_\infty+ \overline{\tau}_\infty'))\big)   \Big) \Bigg\}. \label{FinftyCond}
\end{align}
Finally, the joint PDF of $T_\infty,T_\infty'$ can be obtained by using Bayes' formula, $F_\infty(\tau_\infty,\tau_\infty')=  F_\infty(\tau_\infty)F_\infty(\tau_\infty'\vert T_\infty =\tau_\infty)$. Using the previous expressions  (\ref{correctionForPDFinterval}) and (\ref{FinftyCond}) and simplifying the result at order $\varepsilon$   is given as follows
 \begin{align}
F_\infty(\tau_\infty, \tau_\infty')\simeq  &\frac{e^{-(\overline{\tau}_\infty+\overline{\tau}_\infty')}}{T^2_{\rm RE}} \Bigg[ 1 +   
 \varepsilon \frac{    (1-\alpha- \overline{\tau}_\infty)    }{\overline{\tau}_\infty^{\alpha}     (1-\alpha)}+
  \varepsilon \frac{    (1-\alpha-\overline{\tau}_\infty')    }{ (\overline{\tau}_\infty')^\alpha  (1-\alpha)}  \nonumber \\
& + \frac{\varepsilon}{ (\overline{\tau}_\infty+\overline{\tau}_\infty')^{\alpha}} \left( 1+ \frac{   (\overline{\tau}_\infty + \overline{\tau}_\infty' )^2  - 2 (2-\alpha) (\overline{\tau}_\infty+ \overline{\tau}_\infty')  }{ (2-\alpha) (1-\alpha)} \right) \Bigg]. \label{JointPDFintervals}
\end{align}
The fact that the joint PDF of successive interval lengths does not factorize simply into the product of marginal distributions shows the presence of correlations between them at order $\varepsilon$, due to the presence of the long-term memory.  The scaled covariance can be written as   
\begin{align}
\frac{\text{cov}(T_\infty, T_\infty')}{ \langle T_\infty \rangle \langle T_\infty' \rangle } \simeq  \varepsilon\   \Gamma(2-\alpha) \simeq  \frac{A\ L^2\  \Gamma(2-\alpha)}{l^2\  \langle T_\infty \rangle^{\alpha}}\label{covFormulaIntervals},
\end{align}
which decays as a power-law of the mean of the interval lengths $\langle T_\infty \rangle$ between two threshold upcrossings.  
This formula is one of the main results of the present study, and quantifies the correlation between two successive intervals, in terms of a small number of parameters: $A,\alpha$ characterize the large time behavior of the correlation function, $l=\sqrt{\langle x^2\rangle}$ is the amplitude of fluctuations in the stationary state, and $L$ the threshold value. 
Although our theory is based on a perturbative expansion in powers of $\varepsilon$, here results for the covariance between the durations of successive interval lengths is actually the leading order term because in the Arrhenius paradigm there are no correlations between these variables. Note that at leading order $\langle T_\infty \rangle=\sqrt{\text{var}(T_\infty)}$ and  $\langle T_\infty' \rangle=\sqrt{\text{var}(T_\infty')}$  so that Eq.~(\ref{covFormulaIntervals}) also provides Pearson's correlation coefficient.

To further illustrate the presence of correlations between successive intervals, we calculate the conditional mean of an interval length, given an instance of the length of the previous interval, which is given by
\begin{align}
\frac{\langle T_\infty' \vert T_\infty=  \tau_\infty\rangle}{\langle T_\infty \rangle} \simeq 1 + \varepsilon \left[ \frac{(\tau_\infty/\langle T_\infty \rangle)^{1-\alpha}}{1-\alpha}  - \Gamma(1-\alpha)\right]. \label{PredictionCondTimeForIntervals}
\end{align}
The above expression shows that the interval length between the previous and the next rare event can be expected to be higher than its global average if the previous interval length was observed to be unusually large.  Physically, it means that if the previous inter-event interval length is unusually large, it is likely that, due to the other degrees of freedom, the energy barrier to reach the threshold is higher than usual, and one can expect that the successive inter-event length will tend to be higher than usual because it also faces this higher energy barrier, which, due to the long-term memory, will not relax fast to its average value. Equations~(\ref{covFormulaIntervals}) and (\ref{PredictionCondTimeForIntervals}) together signify the phenomenon of clustering of rare events   due to  the presence of long-term memory.

\section{Last and first passage, starting from a stationary state \label{Last and first passage, starting from a stationary state}}
 
Now, we consider the statistics of other observables, namely the first passage time $T_1$ starting from a stationary state, and the  
 last passage time (LPT) $T_p$, defined as the time since the last occurrence of the rare event. In this case, the distribution $F$ of $T_1$ can be found from Eqs. (\ref{ExpanF}) and (\ref{F1withR0}) using $R_0=0$, so that 
\begin{align}
F(t)=\frac{1}{T_{\rm RE}} \left[e^{-\overline{t}} + \varepsilon\  \overline{t}^{1-\alpha} \frac{\overline{t} -2+ \alpha}{(2-\alpha)(1-\alpha)} e^{-\overline{t}}  \right], \label{eqnForFforR0=0}
\end{align}
as found in \cite{biswas2026correlations}. 
Now, let us form the variable $\ell= T_1+T_p$, which is the duration of the interval containing $t=0$. A stationarity argument states that the initial time can be chosen uniformly in the interval, so that the distribution of $T_1$, given $\ell$ reads $F(t\vert \ell) = \theta(\ell-t)/\ell$,
with $\theta$ the Heaviside step function. If one call $G(\ell)$ the PDF of $\ell$, we have 
\begin{align}
F (t)=\int_0^\infty d\ell \ G(\ell) F(t\vert \ell) = \int_t^\infty G(\ell)/\ell, 
\end{align}
so that we obtain the relation $G(\ell)=-\ell F'(\ell)$. 
Next,  the joint distribution of $T_1,T_p$ is given by $F(t,t_p)=\int_0^\infty d\ell G(\ell) \theta(\ell-t)/\ell \delta(t_p+t- \ell) $, leading to 
\begin{align}
F(t,t_p)=-F'(t+t_p). \label{EqnForJointTandTp}
\end{align}
This gives the value of $F$ at order $\varepsilon$ as  
\begin{align}
F\left( {t}_p,  {t}\right) 
=\frac{  e^{- \bar{t}-\bar{t}_p} }{T_{RE}^2} \left(1+\varepsilon  \frac{   (\bar{t}+\bar{t}_p) \left( \bar{t}+\bar{t}_p- 2(2-\alpha) \right) +   2-3\alpha+\alpha^2    } {(\bar{t}+\bar{t}_p)^{\alpha} (1-\alpha) (2-\alpha)}\right).
\label{joint dist fpt and lpt}
\end{align}
 The above formula provides the first corrections to the joint distribution of  $T_1$ and $T_p$ with respect to the exponential distribution. Their covariance reads
 \begin{align}
\frac{\text{cov}(T_p, T_1)}{ \langle T_p \rangle \langle T_1 \rangle } \simeq  \varepsilon\   \Gamma(2-\alpha) \simeq  \frac{A\ L^2\  \Gamma(2-\alpha)}{l^2\  \langle T_1\rangle^{\alpha}}\label{covFormula},
\end{align}
which decays as a power-law of $\langle T_1\rangle$. Here, in the second equality we have used $T_{\rm  RE}\simeq \langle T_1\rangle$, the result is valid at the same order in $\varepsilon$. It is also informative to calculate the expected mean time to the next crossing event, if one knows the time elapsed since the last crossing event. 
 
We can now ask how much the time elapsed since the last observation of an extreme event influences the time to wait for its next realization. 
For that we consider the distribution $F(t\vert T_p= \tau_p)$, defined as the distribution of $T_1$ conditional on the last passage time taking the value $\tau_p$. This can be done because we know the full joint distribution of $T_1,T_p$ (at order $\varepsilon$). This conditional distribution can be obtained using Bayes' formula
\begin{align}
F(\tau \vert   T_p=\tau_p)= \frac{F(\tau_p , \tau)}{F(\tau_p)},\label{CondDistTTp}
\end{align}
where the marginal law of the LPT (or the FPT) $F(\tau_p)$ is given by  (\ref{eqnForFforR0=0}).  
 Intuitively, we expect that the distribution of FPTs, given that the LPT is small, should correspond to the distribution of $T_\infty$, so that 
\begin{align}
F_\infty(t)=  F(t\vert t_p=0) = \frac{F(t, t_p=0) }{F(t_p=0)}. 
\end{align}
We can check using our formulas (\ref{CondDistTTp}) and (\ref{correctionForPDFinterval}) that this equality is exact at order $\varepsilon$. 

From (\ref{CondDistTTp}), we can calculate the mean FPT conditional on the value of $T_p$, leading to
\begin{align}
\frac{\langle T_1 \vert T_p= \tau_p \rangle}{\langle T_1 \rangle} \simeq 1 + \varepsilon \left[ \frac{(\tau_p/\langle T_p\rangle)^{1-\alpha}}{1-\alpha}  - \Gamma(1-\alpha)\right]. \label{PredictionCondTime}
\end{align}
We can thus see that $\langle T_1 \vert T_p= \tau_p \rangle$ is an increasing function of $\tau_p$. This takes into account the fact that, just after an extreme event, the system of $x(t)$ and the other degrees of freedom may be in a favorable configuration to reach the threshold, so that a next hit to the threshold is more likely. On the other hand, if a long time has elapsed since the last passage, it is likely that the effective energy barrier to be crossed has become larger than usual, so that the mean next passage time can also be expected to be larger than its global average. In other words, due to long-term memory, the memory of the last visits is not forgotten and influences the time to the next extreme event.

It can be noted  that Eqs.~(\ref{covFormula}) and (\ref{PredictionCondTime}) characterizing the correlations between the age (LPT) and the residual time (FPT) are identical to that characterizing the correlations between successive interval lengths of realizing the rare events [see Eqs.~(\ref{covFormulaIntervals}) and (\ref{PredictionCondTimeForIntervals})], although the joint distributions for the respective variables in the two cases are different [see Eqs.~(\ref{joint dist fpt and lpt}) and (\ref{JointPDFintervals})]. In our model,  the non-exponential shape of the distribution of interval lengths has the same origin (long-term memory) as the correlation between successive intervals, contrarily to renewal processes where waiting times can have non-exponential distributions but be otherwise independent.

\section{Length of the current interval and correlation with the next interval \label{Length of the current interval and correlation with the successive interval}}
 We now discuss the joint statistics of the duration of the  current interval ($\ell = T_1+T_p$), containing $t=0$,  and the second passage time $T_2$ (the duration of the next interval). Note that $T_2$ is measured after a lag time of $\tau_w$ at the end of $\ell$ (as discussed earlier in Sec.~\ref{Joint distribution of successive intervals}). As discussed in Sec.~\ref{Last and first passage, starting from a stationary state}, the PDF of $\ell$ reads  $G(\ell)=-\ell F'(\ell)$, where $F(\ell)$ is given by Eq.~(\ref{eqnForFforR0=0}), and the resultant expression at order $\varepsilon$ reads
\begin{align}
G(\ell) = \frac{\overline{\ell} e^{-\overline{\ell}}}{T_{\rm RE}} \left(1+ \varepsilon \frac{\overline{\ell}^{-\alpha} \left(2-4\overline{\ell} + \overline{\ell}^2 - 3 \alpha + 2 \overline{\ell} \alpha + \alpha^2 \right)}{(2-\alpha)(1-\alpha)} \right).
\end{align}
Comparing with Eq.~(\ref{correctionForPDFinterval}), we see that $G(\ell)\propto \ell F_\infty(\ell)$, meaning that the PDF length of the current interval is, up to a constant, the PDF of intervals rescaled by a factor $\ell$, since longer intervals have more likelihood to be selected at a random time (as is well known in the study of the inspection paradox for renewal processes). 

 In turn, the statistics of $T_2$ conditional on $\ell=\tau$ is obviously the same as the PDF of $T_\infty'$ given that $T_\infty=\tau$,  given by (\ref{FinftyCond}). Using Bayes' theorem, we can write the joint distribution of the current and the next interval lengths as $F(\ell, \tau_2)=G(\ell) F_\infty(\tau_2	 \vert T_\infty'=\ell)$. We can now compute the covariance of $T_2,\ell$ that reads
\begin{align}
\frac{\text{cov}(\ell, T_2)}{ \langle \ell \rangle \langle T_2 \rangle } \simeq  \varepsilon\   \frac{\Gamma(3-\alpha)}{2} \simeq  \frac{A\ L^2\  \Gamma(3-\alpha)}{2l^2\  \langle T_1\rangle^{\alpha}}\label{covFormulaCurrNextInterval},
\end{align}
where we have again used the approximation $T_{\rm RE} \simeq \langle T_1 \rangle$, valid at this order.

To further highlight this correlation, we compute the conditional mean of the next interval given an instance of the current interval, denoted as $\langle T_2 \vert \ell \rangle$ and it is given by
\begin{align}
\frac{\langle T_2 \vert \ell \rangle}{\langle T_2 \rangle} \simeq  1 + \varepsilon \left[ \frac{(\ell/\langle T_1\rangle)^{1-\alpha} - \Gamma(3-\alpha)}{1-\alpha}  \right]. \label{CondCurrentNxtIntervals}
\end{align}  
The significance of the above expression is that the length of the successive inter-event interval is affected by the length of the current interval due to the presence of the long-term memory and hence characterizes the presence of correlations between the realizations of these interval lengths. 

\section{Numerical validation \label{sec: Numerical validation}}

\subsection{Passive process: harmonically bound particle with viscoelastic friction}
We shall now validate our analytical formulae against numerical simulations with two examples of stochastic processes with long-term memory. We start with the passive process, $x(t)$,  that satisfies the GLE~(\ref{GLE}), with stationary initial conditions. It is a stationary Gaussian process with its normalized correlation function given by $\phi(t)=E_\alpha(-t^\alpha k/K_{\alpha})$, where $E_\alpha$ is the Mittag-Leffler function.   In our simulations, units are chosen so that $k=K_\alpha=k_B\mathcal{T}=1$.  We have generated stochastic trajectories  $x(t)$ for this process with the prescribed correlation function, $\phi(t)$, which are sampled exactly at times $t_n=n\ dt$, with $dt$ the time step using a modified version \cite{dietrich_fast_1997}  of the circulant matrix algorithm \cite{davies1987tests}, in which the desired covariance matrix is embedded into the circulant matrix and diagonalized efficiently using the fast Fourier transform [see Ref.~\cite{dietrich_fast_1997} for more details]. For the trajectory $x(t)$, we choose as reference (initial time) the time at one-third along its total length. The LPT is then measured as the last time the trajectory crosses $L$ before reaching the reference point. Similarly, the FPT is measured as the first time the trajectory crosses $L$ after the reference point.  We also measure the next crossing time to $L$ after the FPT, which provides the measure for $T_2$. We  perform the same procedure for different choices of the thresholds $L$. 

\subsection{\label{sec:active process}Active process: harmonically bound particle with instantaneous friction and colored noise}
We will also consider the active process $x(t)$ satisfying the equation (in dimensionless variables)
\begin{align}
& \dot{x}=-x + \xi(t), &\langle \xi(t)\xi(t')\rangle=2H(2H-1)/\vert t-t'\vert^{2-2H}, \label{ActiveProcess}
 \end{align}
 that was considered in Ref.~\cite{Sliusarenko2010}. For this process, we have \cite{Sliusarenko2010}
\begin{align}
&l^2=\langle x^2\rangle_s=\Gamma(1+2H), \ \ \alpha=2-2H,\ \   \kappa=2 ,\label{alphaActive}\\
&A=\frac{2H(2H-1)}{\Gamma(1+2H)}=\frac{1}{\Gamma(1-\alpha)}, \label{AForActive}\\
&\phi(\tau)= \frac{ e^{-\tau} \Gamma(1+2H) + e^{\tau} \Gamma(1+2H,\tau) + \frac{\tau^{1+2H} e^{-\tau}}{1+2H} M(1+2H; 2+2H, \tau) - 2\tau^{2H}}{2 \Gamma(1+2H)},
\end{align}
where $\Gamma(\cdot,\cdot)$ is the  upper  incomplete gamma function and $M$ denotes the Kummer function. 
The above process displays long-term memory with $\phi(\tau) \sim A/\tau^\alpha$ at large times with  exponent $\alpha$ and prefactor $A$  given by Eqs.~(\ref{alphaActive}) and (\ref{AForActive}) respectively.  Note that long-term memory exists when $0<\alpha<1$,  corresponding to  $1/2<H<1$, for which $A>0$. 

\subsection{Numerical results}

We first compare Eq.~(\ref{covFormula}) for the covariance between the LPT and the FPT against numerical simulations  for   passive [Fig.~\ref{Fig_Cov_T_Tp}(a)] and active  [Fig.~\ref{Fig_Cov_T_Tp}(b)] processes, for various values of $\alpha$, with very good agreement between theory and simulations.  Note that in  Fig.~\ref{Fig_Cov_T_Tp} (and subsequently in Fig.~\ref{Fig_Cov_T2_l}), the control parameter is always $L$ which is varied and as result, we obtain different values of $\langle T_1 \rangle$.
Interestingly, on these graphs, we include data with values of the time step that are not very small compared to $t^*$, for which the theory is \textit{a priori} not valid. However,   the hypothesis that the process is scale invariant for displacements at small times near the threshold $L$ is not a key hypothesis of the theory. A more complex dynamics, possibly with multiple microscopic time scales (here, $dt$ and $t^*$) would only lead to a rescaling of $T_{\rm RE}$, that depend on a time integral of the PDF of positions at small times after a crossing, see \cite{levernier2020kinetics}.  Here, we take this into account by using $\langle T_1 \rangle $ instead of $T_{\rm RE}$ to calculate $\varepsilon$ (results will be valid at the same order). The fact that the theory works also for not-too-small values of $dt$ thus confirm that the correlations between $T_1,T_p$, once rescaled by their average values, mostly depends on the large scale dynamical properties.

 Of note, for both active and passive processes, one has  $A=1/\Gamma(1-\alpha)$ as a consequence of the requirement that in the limit $\alpha\to1$ one obtains a Markovian process with exponential correlations. In this case, the prefactor in the correlations (\ref{covFormulaIntervals}) or  (\ref{covFormula}) is proportional to $\Gamma(2-\alpha)/\Gamma(1-\alpha)=1-\alpha$ and vanishes in the limit $\alpha\to1$, where long-term memory disappears. As well, the memory of the last passage time or of the previous interval length disappears in the formulas for the conditional mean FPTs (\ref{PredictionCondTimeForIntervals}) and (\ref{PredictionCondTime}).
For processes with correlations decaying as $1/t$ we may still expect some effects of   memory \cite{coghi2025accelerated} which are unlikely to be described by our approach, since other corrections  that scale  as $1/\langle T_1 \rangle\sim e^{-L^2/2l^2}$ may appear which are not due to long-term memory.

\begin{figure*}[t!]
 \centering
\includegraphics[width=\columnwidth]{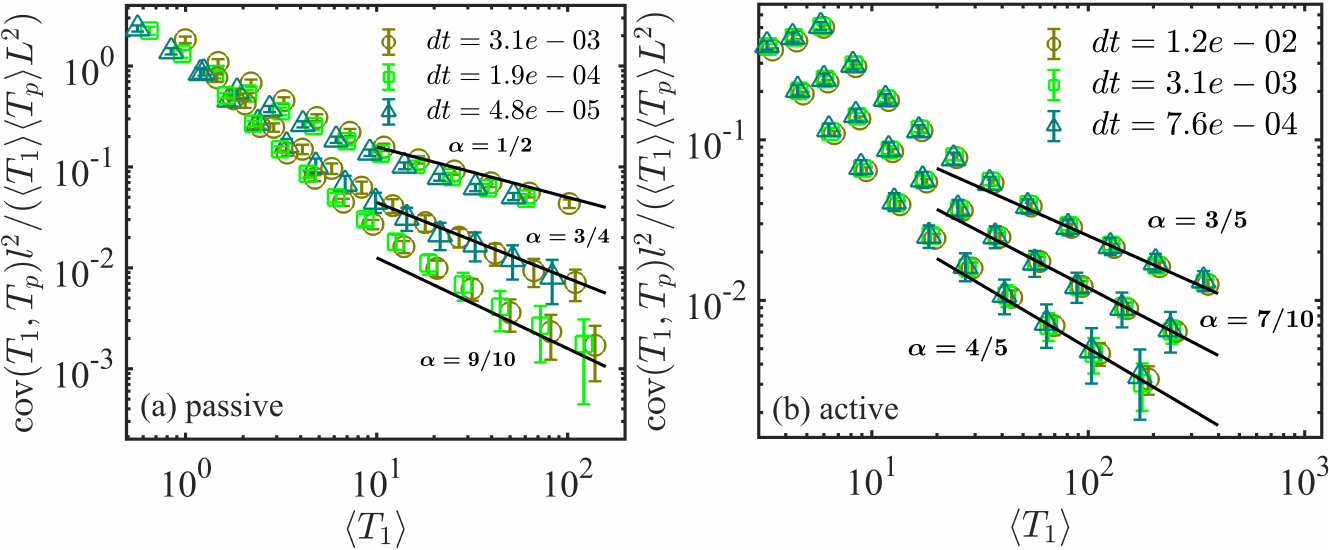}
\caption{\textbf{Correlations between $T_1$ and $T_p$ for (a) passive process and (b) active process, illustrated by their normalized covariance.} The scaled covariance, $\text{cov}(T_1,T_p)l^2/(\langle T_1 \rangle \langle T_p \rangle L^2)$ is plotted against the mean first passage time, $\langle T_1 \rangle$ for the (a) passive process with $\alpha=1/2,  3/4$ and $9/10$, and for the (b) active process with $\alpha=3/5,  7/10$ and $4/5$. Symbols are simulation results for various values of the time step $dt$ (as indicated in the legend). Lines are analytical predictions (\ref{covFormula}), with $\varepsilon=L^2A/(l^2\langle T_1\rangle^{\alpha})$. }
\label{Fig_Cov_T_Tp}
\end{figure*}

Next we compare Eq.~(\ref{PredictionCondTime}) for the conditional mean  first passage given an instance of the last passage, against results from simulations for the passive [Figs.~\ref{Fig_Conditional T_Tp passive}(a) and (b)] and active processes [Figs.~\ref{Fig_Conditional T_Tp passive}(c) and (d)]. These figures show a good agreement with the theory for various values of $\alpha$ and for different choices of the target thresholds, $L$.

\begin{figure*}[t!]
 \centering
\includegraphics[width=\columnwidth]{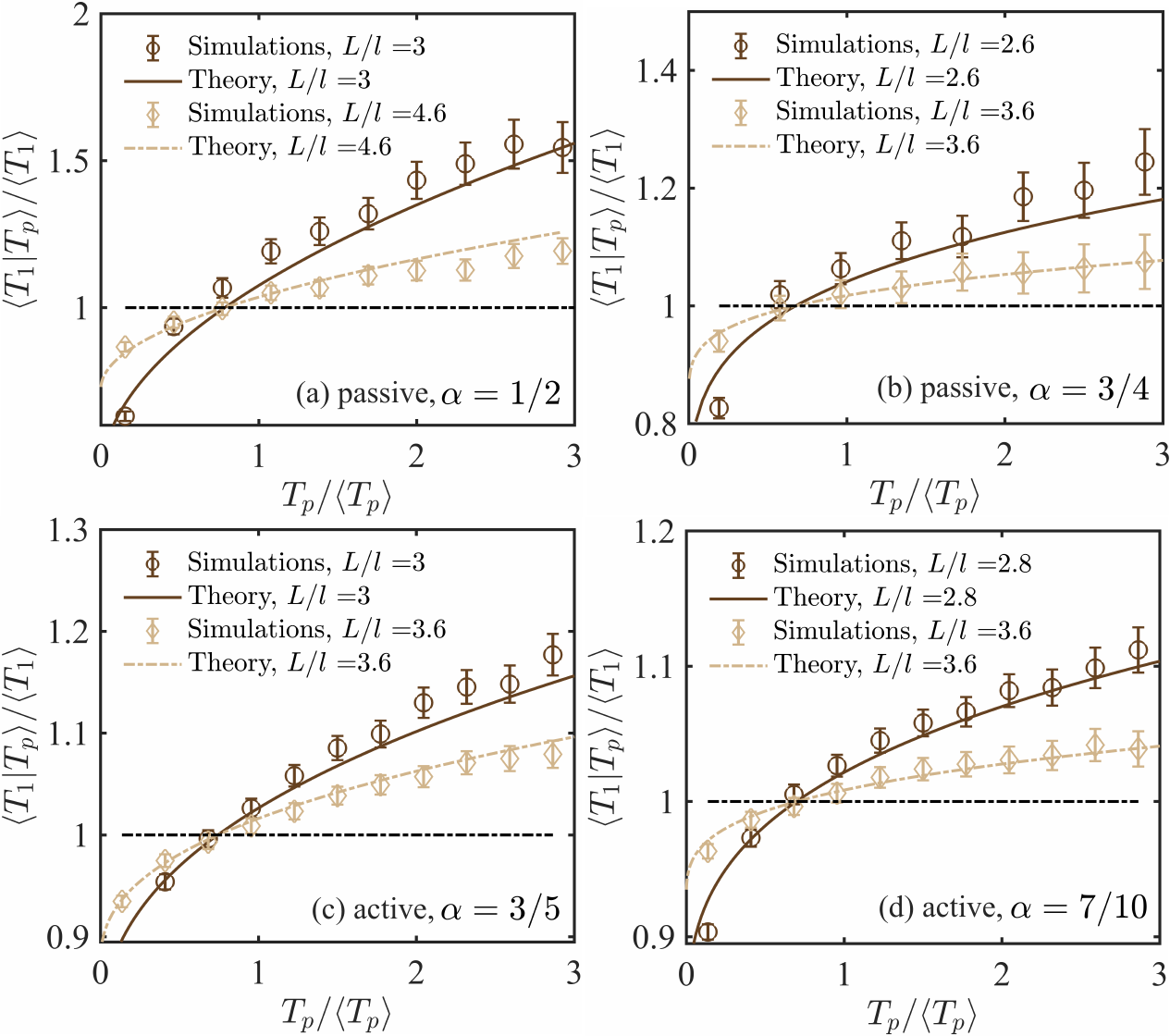}
\caption{\textbf{Mean residual time conditioned on the last passage time for the passive process [in panels (a) and (b)] and for the active process [in panels (c) and (d)].}   The variation of the mean FPT conditional on the value of $T_p$, is shown for the passive process for (a) $\alpha=1/2$ and (b) $\alpha=3/4$, and for the active process for (c) $\alpha=3/5$ and (d) $\alpha=7/10$. Symbols: simulation results for various values of the thresholds, $L/l$ (as indicated in the legends) and for $dt=3.81\times 10^{-4}$ when $\alpha=1/2$, $dt=9.54\times 10^{-5}$ when $\alpha=3/4$ and $dt=1.22\times 10^{-2}$ for the active cases. Solid lines represent the prediction (\ref{PredictionCondTime}), with $\varepsilon=L^2A/(l^2\langle T_1 \rangle^{\alpha})$.  }
\label{Fig_Conditional T_Tp passive}
\end{figure*}

Next,  we consider the covariance of the second interval and the current interval, again for the passive [Fig.~\ref{Fig_Cov_T2_l}(a)] and active [Fig.~\ref{Fig_Cov_T2_l}(b)] processes, showing again good agreement with the analytical prediction (\ref{covFormulaCurrNextInterval}). 
The result in Eq.~(\ref{CondCurrentNxtIntervals}) for the  mean of the successive interval length conditioned on the length of the current interval is compared with  simulations in Figs.~\ref{Fig_combined_Conditional T2_and_currentInterval}(a) and (b) showing a good agreement. A similar figure for the active process is shown in Figs.~\ref{Fig_combined_Conditional T2_and_currentInterval}(c) and (d).

\begin{figure*}[t!]
 \centering
\includegraphics[width=\columnwidth]{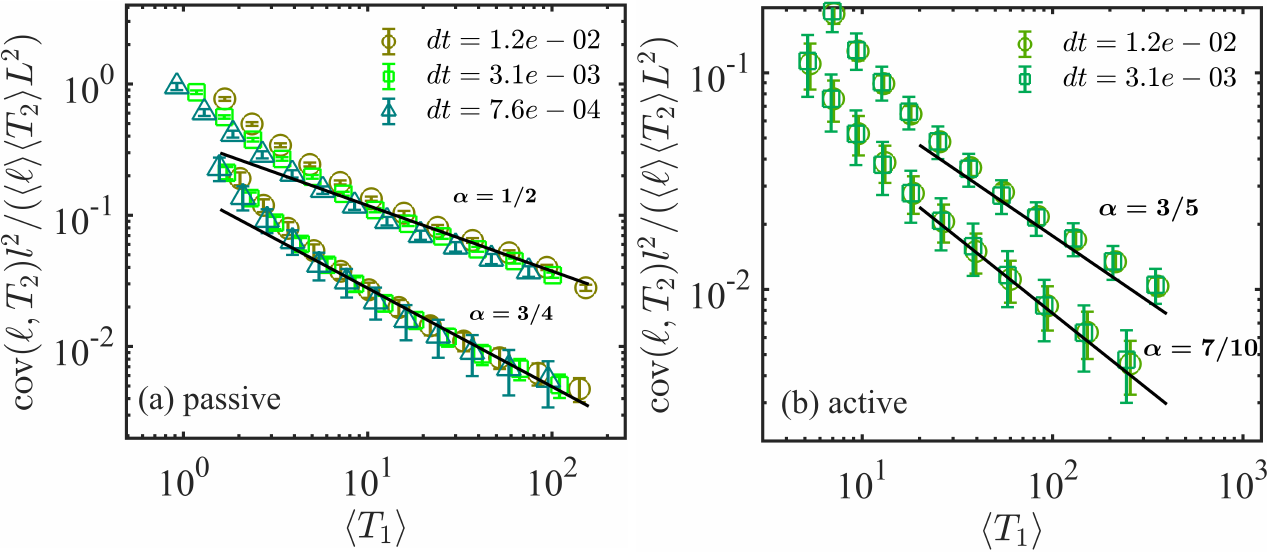}
\caption{\textbf{Correlations between the length of the current and the next interval, $\ell$ and $T_2$ respectively, for (a) passive process and (b) active process illustrated by their normalized covariance.} The scaled covariance, $\text{cov}(\ell,T_2)l^2/(\langle \ell \rangle \langle T_2 \rangle L^2)$ is plotted against the mean first passage time, $\langle T_1 \rangle$ with $\alpha=1/2$ and  $3/4$ for (a) and $\alpha=3/5$ and  $7/10$ for (b). Symbols are simulation results for various values of the time step $dt$ (as indicated in the legend). The parameter $\tau_w=1.0$ in (a) and (b).  Lines are analytical predictions (\ref{covFormulaCurrNextInterval}), with $\varepsilon=L^2A/(l^2\langle T_1 \rangle^{\alpha})$. }
\label{Fig_Cov_T2_l}
\end{figure*} 

\begin{figure*}[t!]
 \centering
\includegraphics[width=\columnwidth]{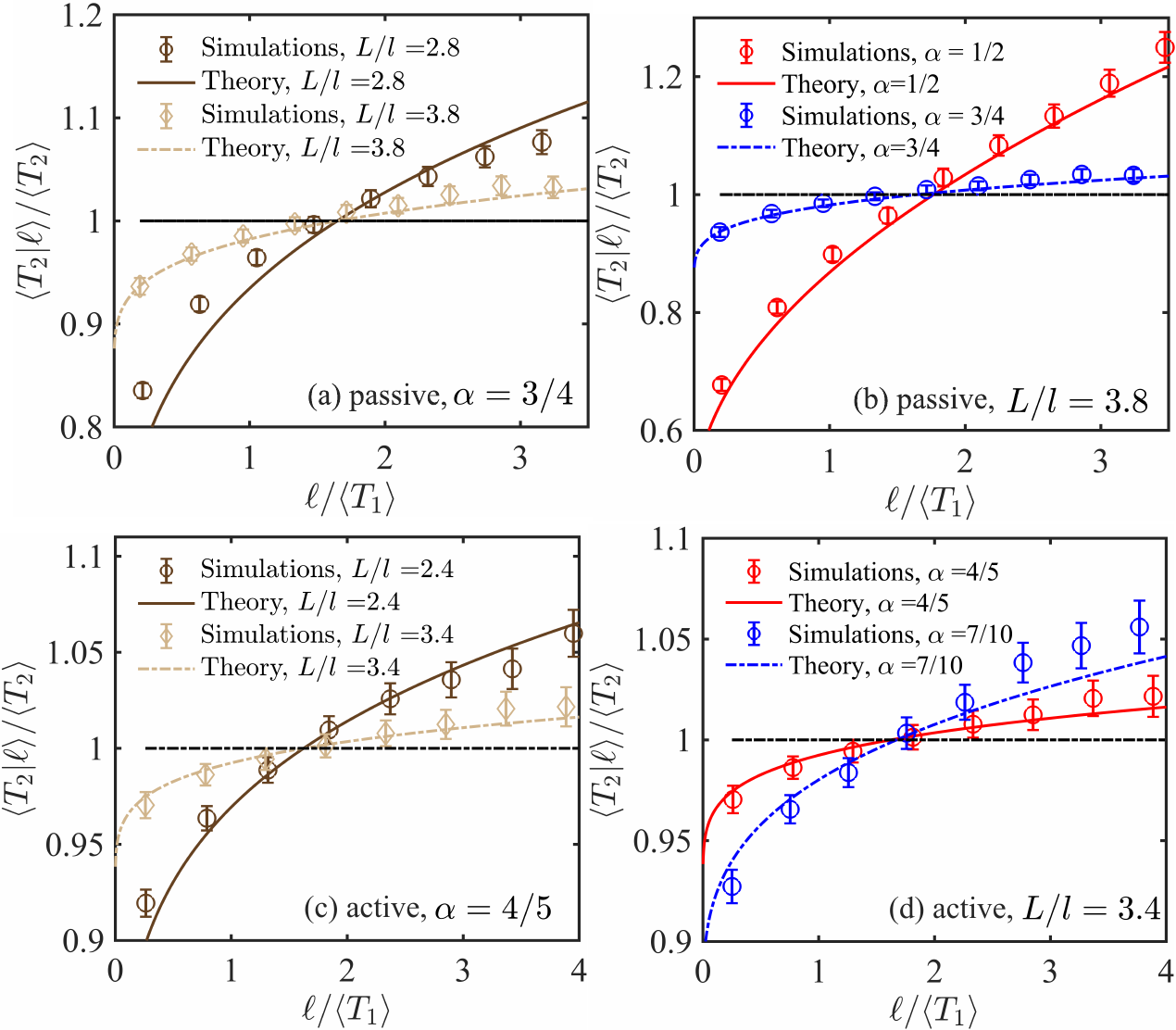}
\caption{\textbf{Mean of $T_2$ conditioned on $\ell$ and plotted against $\ell/\langle T_1 \rangle$ for passive process [in panels (a) and (b)] and for active process [in panels (c) and (d)].} Symbols: simulation results for  various values of the thresholds, $L/l$ (as indicated in the legends) in (a) keeping $\alpha=3/4$ fixed and in (c) keeping $\alpha=4/5$ fixed, and for various values of $\alpha$ (as indicated in legends) in (b) keeping $L/l=3.8$ fixed and in (d) keeping $L/l=3.4$ fixed. Solid lines represent the prediction (\ref{CondCurrentNxtIntervals}), with $\varepsilon=L^2A/(l^2\langle T_1\rangle^{\alpha})$. The plots in (a) and (b)  are for $dt=1.53\times 10^{-3}$ for $\alpha=3/4$ and $dt=2.44\times 10^{-2}$ for $\alpha=1/2$ whereas $dt=1.22\times 10^{-2}$ for the active cases. The parameter $\tau_w=1.0$, in all the plots.}
\label{Fig_combined_Conditional T2_and_currentInterval}
\end{figure*}

\section{\label{sec:conclusion}Conclusion}

In summary, we have quantified analytically the presence of correlations in the occurrences of rare events on the basis of non-Markovian Gaussian stochastic processes with long-term memory. Our formalism is based on a perturbative approach to take into account the impact of long-term memory at leading order beyond Arrhenius law. Such formalism was introduced in Ref.~\cite{biswas2026correlations} for the first and second passage times. Here, we have generalized it  to more general initial conditions, enabling us to describe the statistics of other observables. In particular our analysis shows the presence of correlations between successive interval durations, and how the time to a next event depends on the duration of the previous occurrence of rare events, which is a key feature of the clustering of rare events \cite{bunde2005long}.  These correlations are characterized by a small number of parameters: the mean FPT, the threshold level $L$, and the properties of the correlation function at long times. A stationarity argument also reveals correlations between the residual time to the next rare event and the last passage time (the age), also as a consequence of long-term memory. A self-consistency check of the formalism comes from  the fact that the PDF of interval lengths is equal to the PDF of residual times, conditional on a small last passage time. Our results are validated using extensive numerical simulations for various observables for both active and passive stochastic processes with long-term memory that are relevant in various physical processes (dynamics of polymers, proteins, tracers in viscoelastic fluids...). It is to be noted that geophysical time series often display the long-term memory property  \cite{bunde2005long,bunde2013there} in which case it will be interesting to seek the relevance of our theory in such contexts.

In the present study, although we focused on processes with long-term memory, one can postulate that our theory can be extended to processes with finite memory, at least when the memory time becomes of the order of the Arrhenius time. Another interesting extension would be to consider the case of the correlations between successive barrier crossing times, which would require studying non-Gaussian dynamics. 
However, it is likely that, for a scale invariant friction kernel, correlations between these times will still exist, and the fact that our formulas  depend on  parameters characterizing the dynamics near the top or the bottom of the potential suggests a possible generalization for non-Gaussian potentials. For non-harmonic potentials, for active systems, a key ingredient would be to evaluate the stationary PDF $p_s(x)$, possibly with optimal path methods~\cite{meerson2024fractional}. Furthermore, we may iterate our approach and  calculate the joint statistics of more than two observables, like $T_1,...T_n$. We plan to explore these aspects in future studies.
 
\hspace{2cm}
 
A.B. and T.G. acknowledge support of the grant \textit{ComplexEncounters}, ANR-21-CE30-0020. T.G. thanks Olivier Bénichou, Raphael Voituriez and Hamid Kellay for interesting discussions. Computer time for this study was provided by the computing facilities MCIA (Mesocentre de Calcul Intensif Aquitain) of the Universit\'e de Bordeaux and of the  Universit\'e de Pau et des Pays de l’Adour.


\appendix

\vspace{2cm}

\bibliographystyle{iopart-num}

\providecommand{\newblock}{}

\end{document}